# CEPC Status

*Jie Gao*[1,2]

[1]Institute of High Energy Physics, CAS, Yuquan Road 19, 100049, Beijing, China
[2]Samuel Ting Institute and School of Physics, Nanjing University, No. 22 Hankou Road, 210093, Nanjing, China

**Abstract.** In this article we give a comprehensive overview of the CEPC project status, with its history and the development timeline for future. The status of both the CEPC accelerator EDR and the detector, AGORA, is given together with the technology development for the industrial production in detail. The operating BEPCII-U and BEPCII-UP projects at IHEP are described. The key technologies for the future, such as the IBS SC high field dipole magnet, the plasma based accelerator technology, and the C3 technology development are also reported. IHEP as the host lab and China as the host country of CEPC, their development histories, status and the future potentials have also been analysed with long-term vision.

## 1 Introduction

In Sept. 2012, Circular Electron Positron Collider (CEPC) as a Higgs factory to be constructed in China was proposed by Chinese scientists. As a staging possibility, a Super proton-proton Collider (SppC) was proposed also to be constructed in the same tunnel beside the CEPC, with the later ep and eA collision possibilities to explore the physics experimental potential in a maximum way of CEPC-SppC collider complex. The CEPC accelerator complex comprises four accelerators: a 30 GeV Linac, a 1.1 GeV Damping Ring, a Booster capable of achieving energies up to 180 GeV, and a Collider operating at varying energy modes, Z, W, H and top pair. The Linac and the Damping ring are on the surface, while the Booster and Collider are housed in a 100 km circumference underground tunnel, as shown in Figure 1.

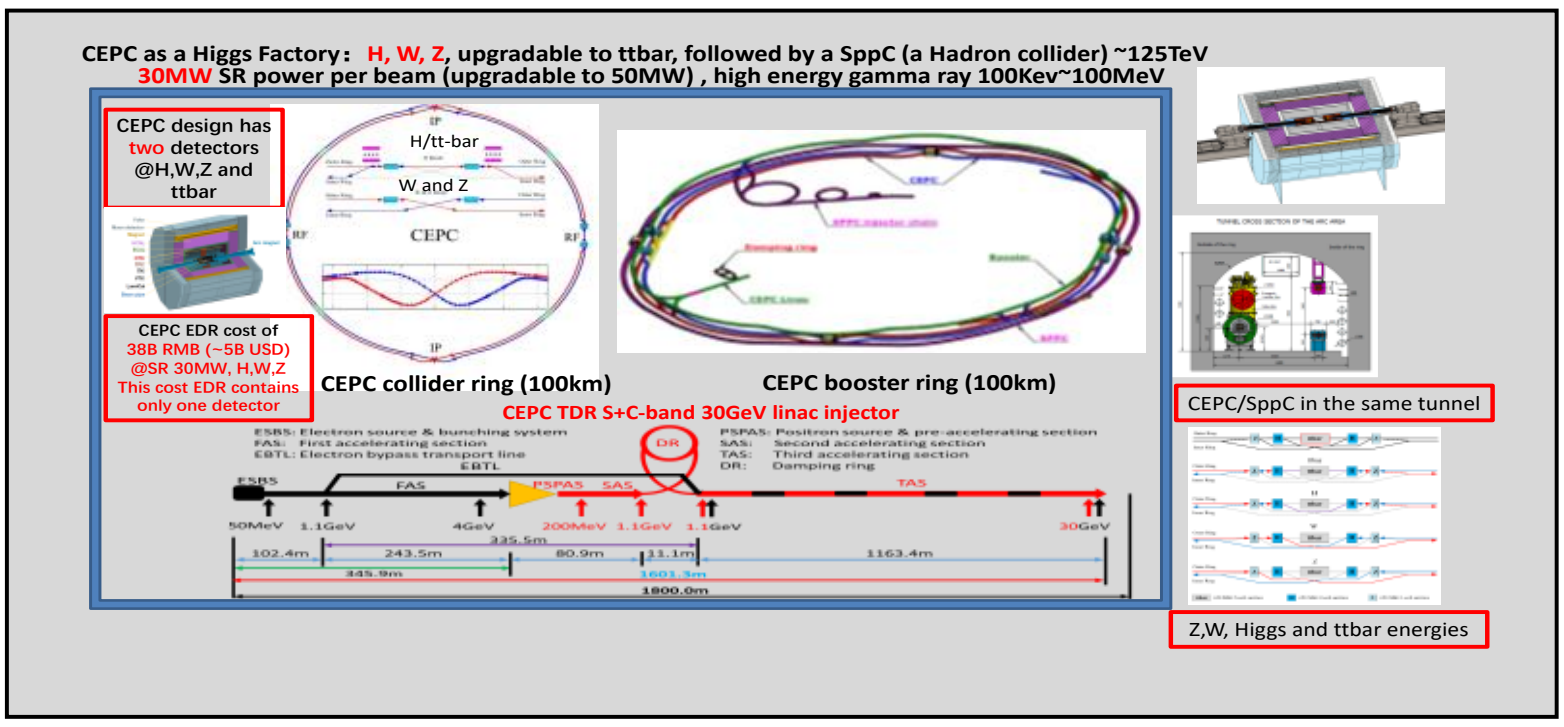

**Fig. 1.** The layout of the CEPC-SppC.

The CEPC collider TDR/EDR parameters are shown in Table 1, with the operation scenarios as follows: Higgs 10 years, Z-pole 2 years, W 1 year, and ttbar 5 years as an upgrade option. The CEPC accelerator TDR has been completed in 2023 and published in 2024 [1], where the TDR technology development is shown in Figure 2, with the relevant technologies being also included in the 4th generation 6 GeV synchrotron light source, HEPS, completed in 2025.

**Table 1.** CEPC collider parameters in TDR/EDR.

| | **Higgs** | **Z** | **W** | $t\bar{t}$ |
|---|---|---|---|---|
| Number of IPs | 2 | | | |
| Circumference (km) | 99.955 | | | |
| SR power per beam (MW) | 30 | | | |
| Energy (GeV) | 120 | 45.5 | 80 | 180 |
| Bunch number | 268 | 11934 | 1297 | 35 |
| Emittance $\varepsilon_x/\varepsilon_y$ (nm/pm) | 0.64/1.3 | 0.27/1.4 | 0.87/1.7 | 1.4/4.7 |
| Beam size at IP $\sigma_x/\sigma_y$ (μm/nm) | 14/36 | 6/35 | 13/42 | 39/113 |
| Bunch length (natural/total) (mm) | 2.3/4.1 | 2.5/8.7 | 2.5/4.9 | 2.2/2.9 |
| Beam-beam parameters $\xi_x/\xi_y$ | 0.015/0.11 | 0.004/0.127 | 0.012/0.113 | 0.071/0.1 |
| RF frequency (MHz) | 650 | | | |
| Luminosity per IP ($10^{34}$ $cm^{-2}$ $s^{-1}$) | 5.0 | 115 | 16 | 0.5 |

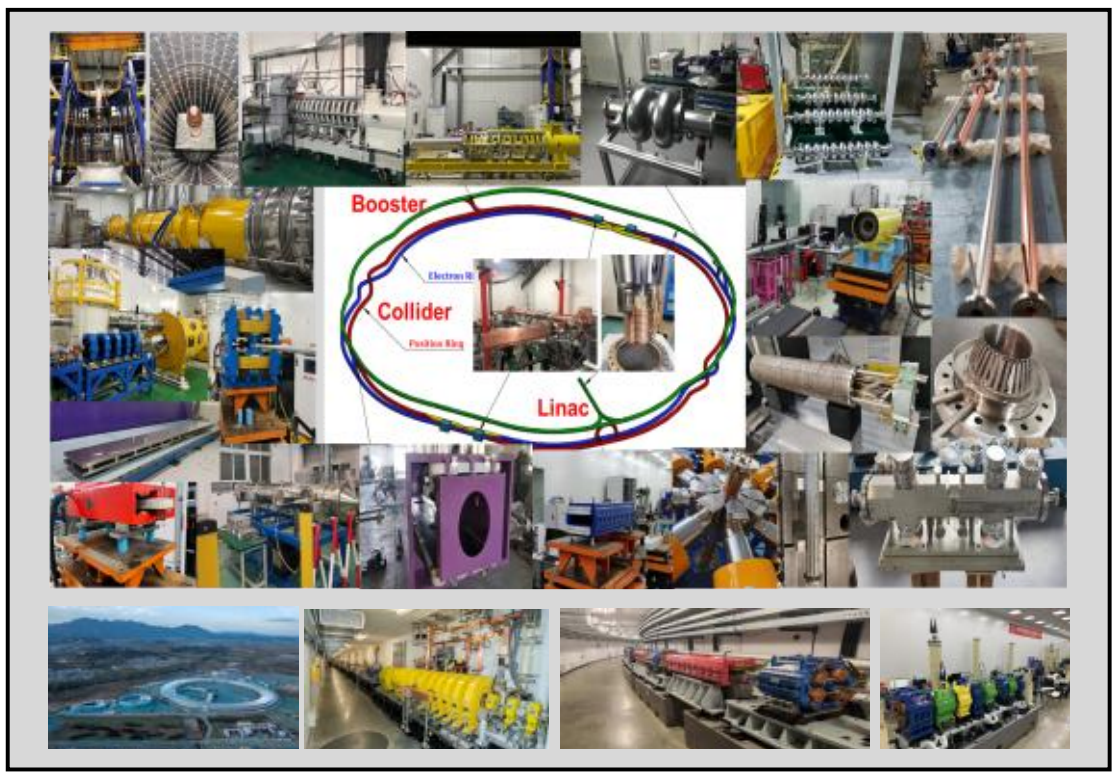

**Fig. 2.** The CEPC accelerator TDR technology development including the 4th generation 6 GeV synchrotron light source, HEPS, completed in 2025 in IHEP.

The CEPC development history and timeline is shown in Figure 3, aiming for the application to Chinese government for the $16^{th}$ five-year-plan (2030-2035) to start the construction.

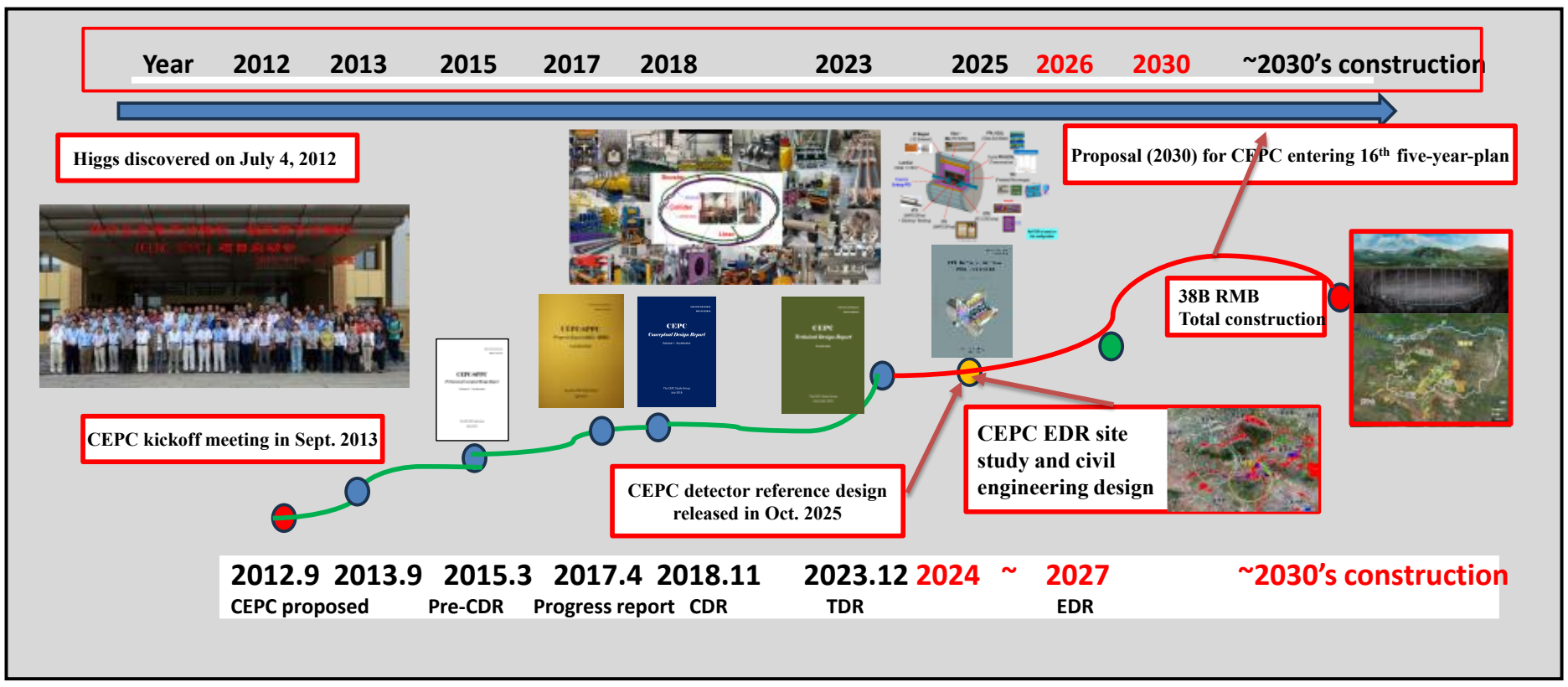

**Fig. 3.** The CEPC development history and timeline.

# 2 CEPC EDR status

The CEPC entered the Engineering Design Report (EDR) phase since Jan. 2024, with the preliminary goal to complete the EDR by the end of 2027 with the aim of engineering and industrial preparation before the start of the construction. In this section, we will show some key technologies’ development and industrial preparations in EDR [2].

## 2.1 CEPC accelerator EDR key technology developments

To reduce the construction cost and the fabrication time, since 2024, CEPC booster dipole magnet automatic production line has been designed and constructed, as shown in Figure 4, in which the first 1/3 of the production line has been completed in 2026 with 1/3 of the booster dipole magnet iron core fabricated by this production line.

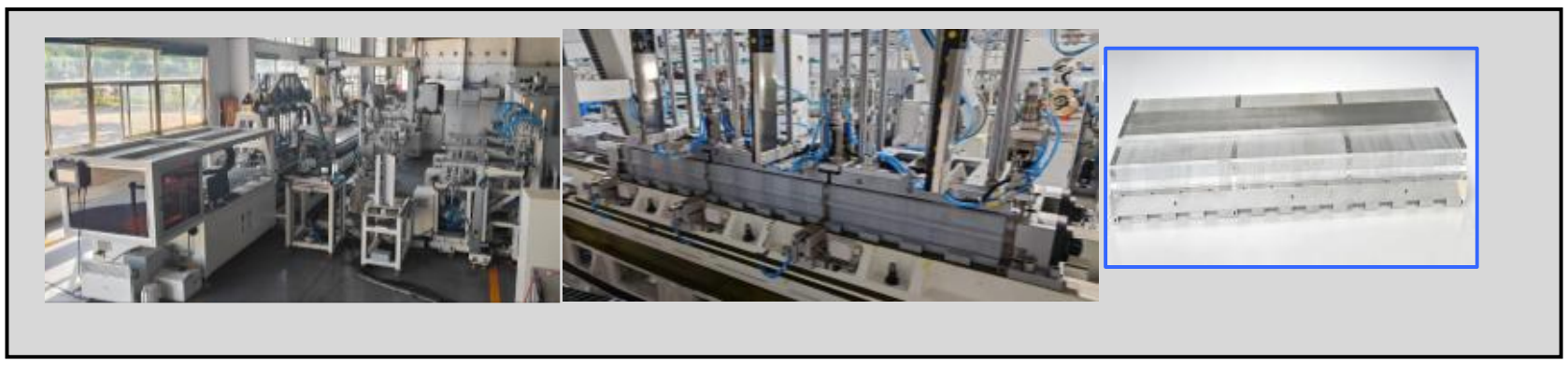

**Fig. 4.** The CEPC booster dipole magnet automatic production line (left) and the iron core of the first 1/3 of the dipole magnet fabricated by this production line.

The total length of the CEPC collider ring vacuum chamber is about 200 km, which should be NEG coated to guarantee the designed vacuum values. To reduce the construction cost and the fabrication time, an automatic vacuum chamber NEG coating line has been designed and fabricated since 2024, as shown in Figure 5, which is under operation test and will be completed in 2027.

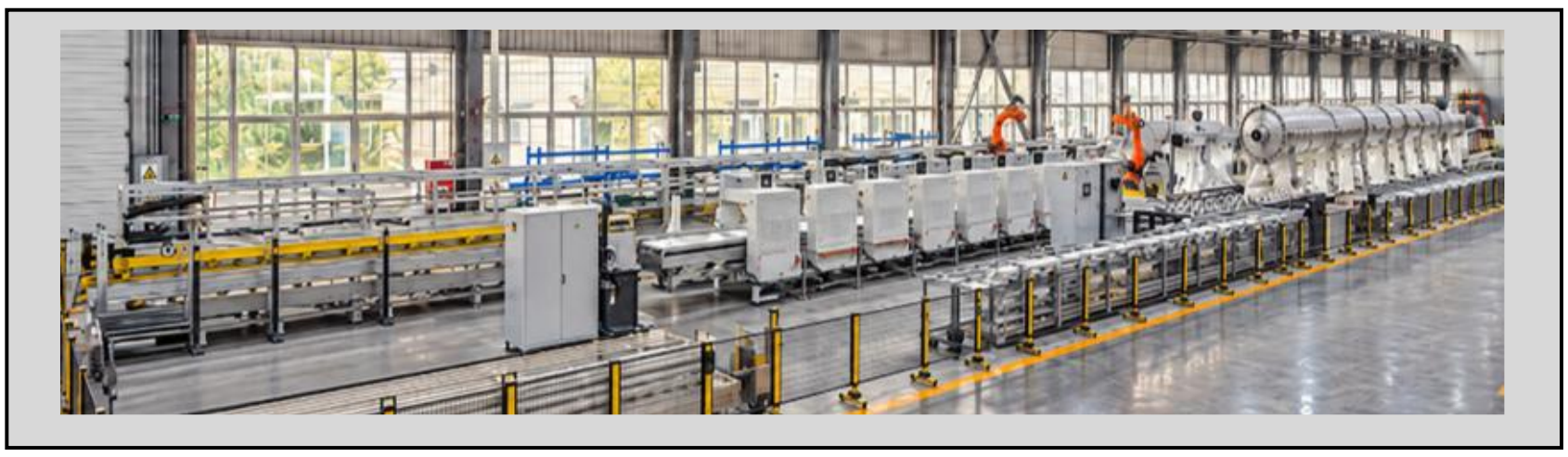

**Fig. 5.** The CEPC vacuum NEG coating automatic production line.

To reduce CEPC operating AC power, the development of the 650 MHz 800 kW CW high efficiency klystrons in the collider rings is crucial, and steady R&D activities have been carried out for more than 10 years. With the high efficiency of 78.5% reached in 2024, a multi-beam klystron and an energy-recovery high efficiency klystron, with efficiencies of 80.5% and 85%, respectively, will both be completed in early 2027. Concerning the C-band (5720 MHz) 80 MW klystron development for the CEPC 30 GeV linac injector, it has been completed in 2026 with 56 MW output power reached during the first round test, and further test towards the 80 MW designed goal will be continued in 2027. Both the 650 MHz and C-band klystrons’ development status is shown in Figure 6.

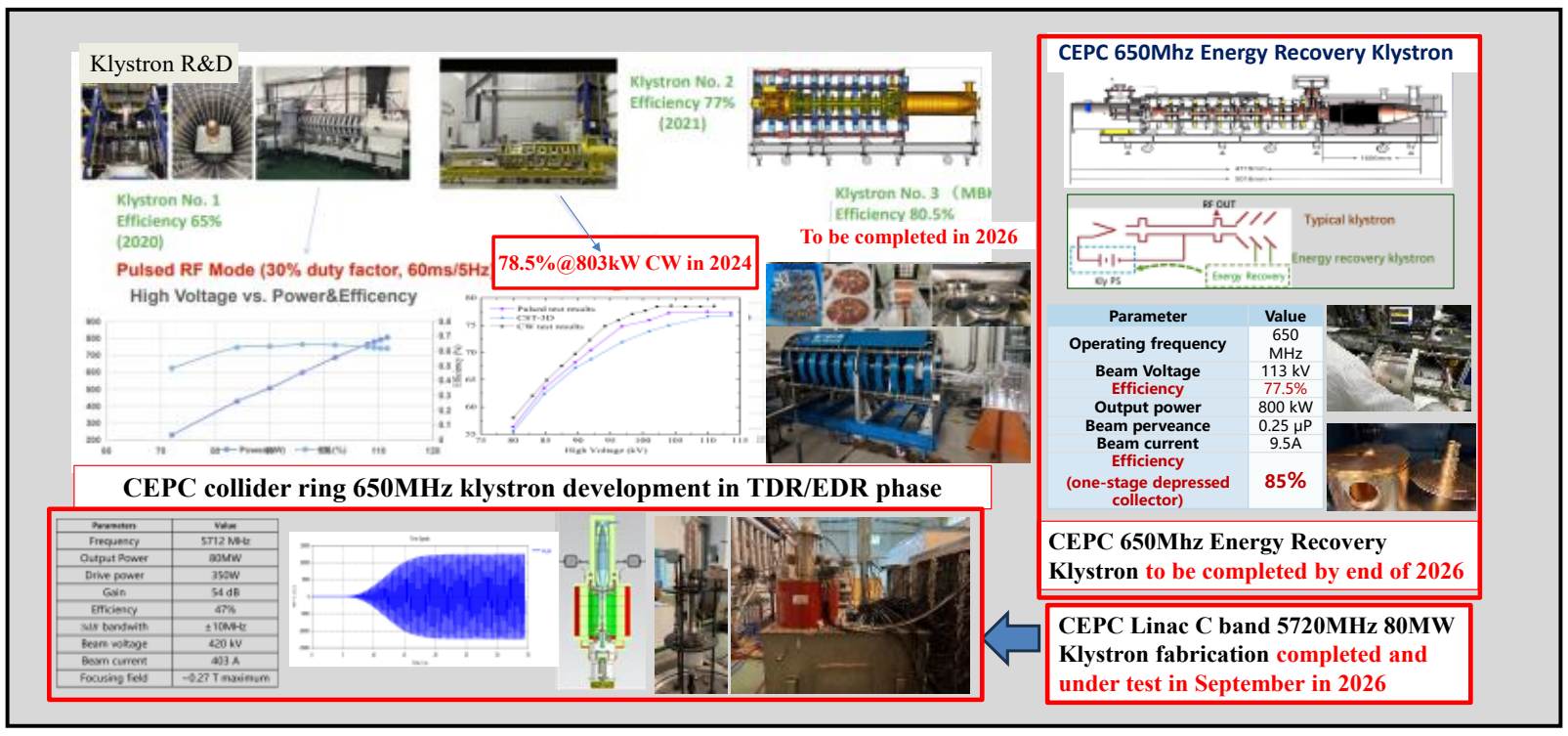

| Parameters | Value |
| --- | --- |
| Frequency | 5712 MHz |
| Output Power | 80MW |
| Drive power | 350W |
| Gain | 54 dB |
| Efficiency | 47% |
| 3dB bandwith | ±10MHz |
| Beam voltage | 420 kV |
| Beam current | 403 A |
| Focusing field | ~0.27 T maximum |

| Parameter | Value |
| --- | --- |
| **Operating frequency** | 650 MHz |
| **Beam Voltage** | 113 kV |
| **Efficiency** | 77.5% |
| **Output power** | 800 kW |
| **Beam perveance** | 0.25 μP |
| **Beam current** | 9.5A |
| **Efficiency (one-stage depressed collector)** | **85%** |

**Fig. 6.** The CEPC 650 MHz high power high efficiency klystrons and the 80 MW C-band klystron development.

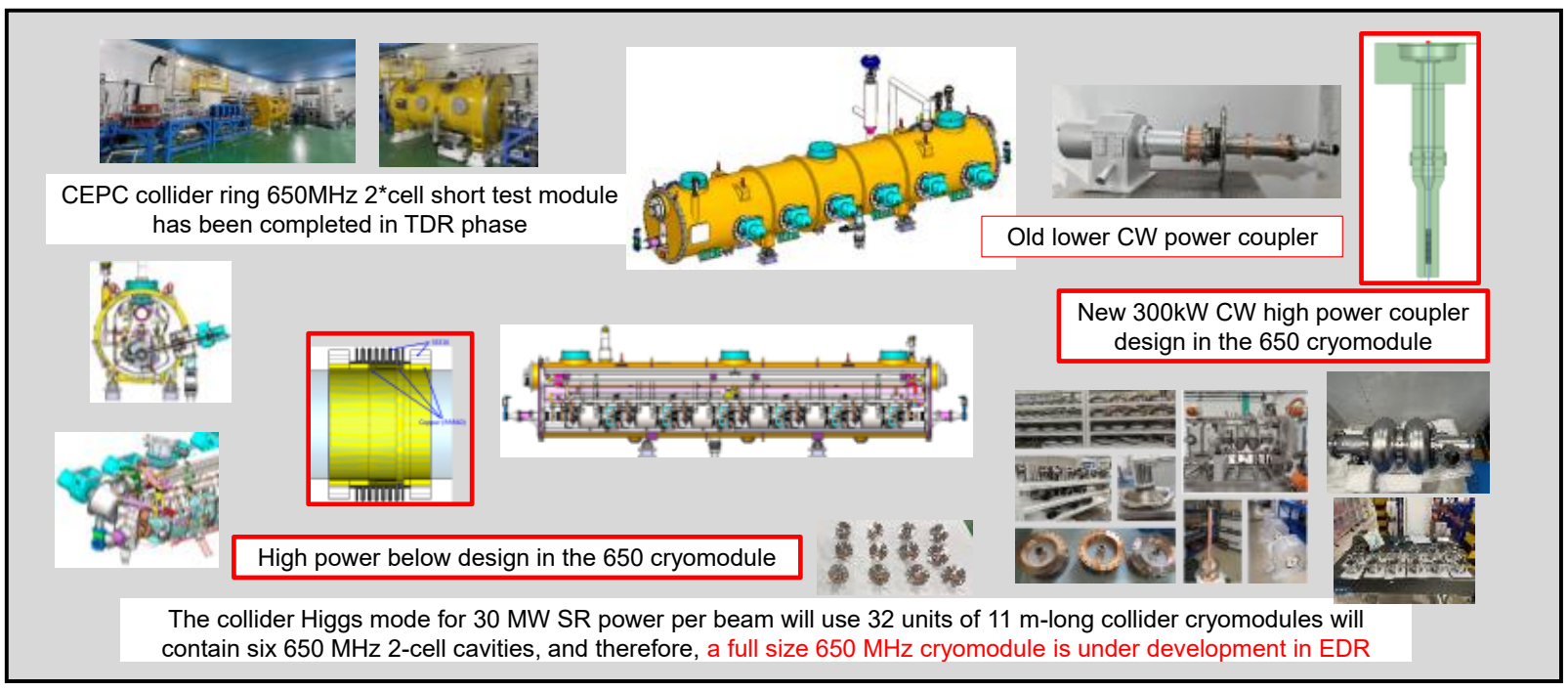

**Fig. 7.** The CEPC 650 MHz full-size cryomodule with 6×2 cell cavities equipped with 300 kW CW high power couplers.

Concerning the 650 MHz full-size SC cryomodule development, which consists of 6×2 cell cavities equipped with 300 kW CW high power couplers, as shown in Figure 7, it will be completed by the end of 2027.

In terms of an alternative technology for CEPC C-band linac, a 0.5 m-long structure with iris diameter of 5 mm has been tested achieving an accelerating gradient of 128.5 MV/m. In addition, a 1 m-long structure with 10 mm iris diameter has been fabricated and will be tested with 80 MW C-band klystron with expected accelerating gradient of 144 MV/m, as shown in Figure 8.

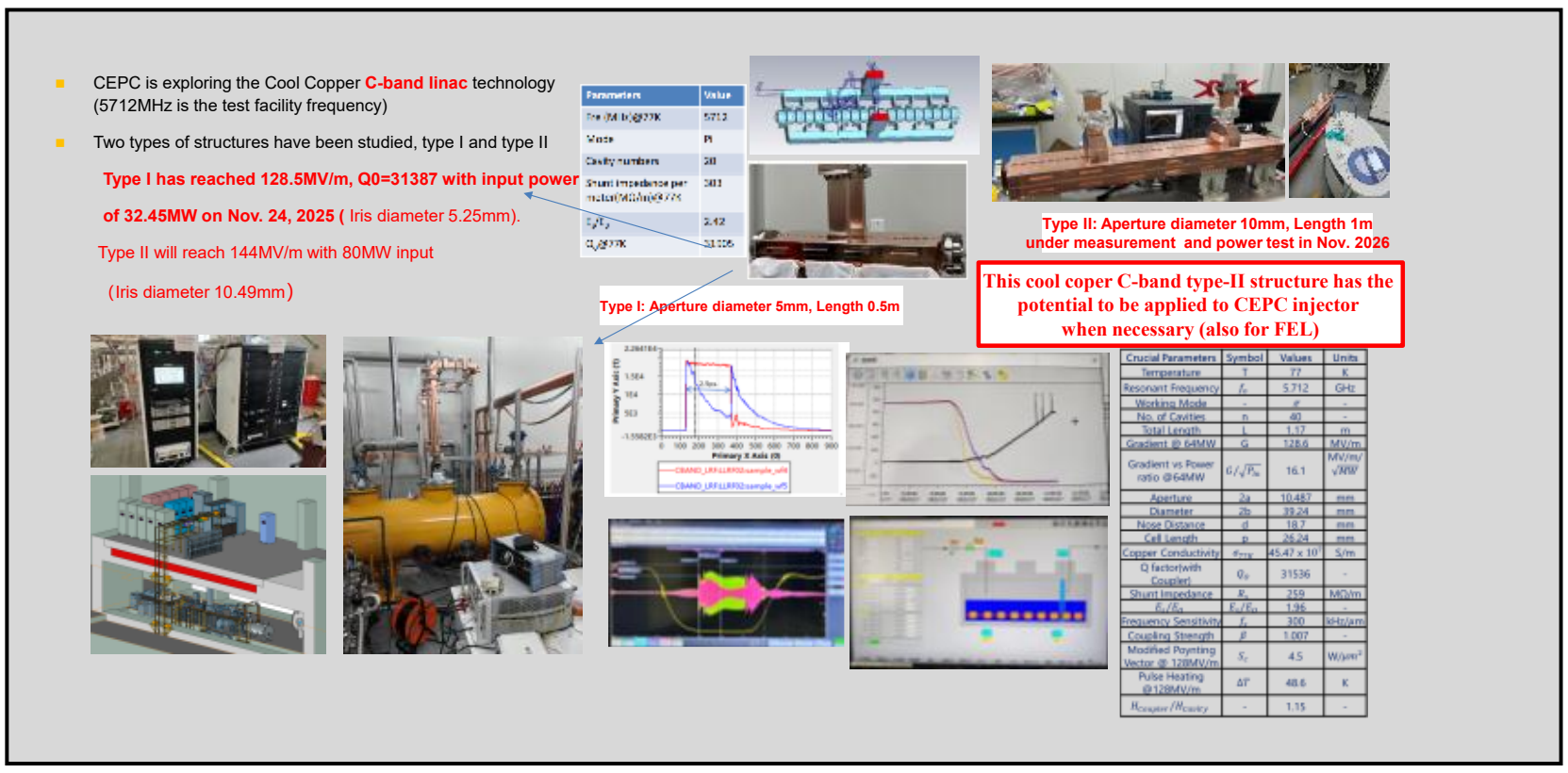

| Parameters | Value |
| --- | --- |
| Fre (MHz)@77K | 5712 |
| Mode | Pi |
| Cavity numbers | 20 |
| Shunt impedance per meter(MΩ/m)@77K | [illegible] |
| $E_p/E_a$ | 2.42 |
| $Q_0$@77K | [illegible] |

| Crucial Parameters | Symbol | Values | Units |
| --- | --- | --- | --- |
| Temperature | T | 77 | K |
| Resonant Frequency | $f_o$ | 5.712 | GHz |
| Working Mode | - | $\pi$ | - |
| No. of Cavities | n | 40 | - |
| Total Length | L | 1.17 | m |
| Gradient @ 64MW | G | 128.6 | MV/m |
| Gradient vs Power ratio @64MW | $G/\sqrt{P_{in}}$ | 16.1 | MV/m/$\sqrt{MW}$ |
| Aperture | 2a | 10.487 | mm |
| Diameter | 2b | 39.24 | mm |
| Nose Distance | d | 18.7 | mm |
| Cell Length | p | 26.24 | mm |
| Copper Conductivity | $\sigma_{77K}$ | $45.47 \times 10^7$ | S/m |
| Q factor(with Coupler) | $Q_0$ | 31536 | - |
| Shunt Impedance | $R_s$ | 259 | MΩ/m |
| $E_s/E_a$ | $E_s/E_a$ | 1.96 | - |
| Frequency Sensitivity | $f_s$ | 300 | kHz/μm |
| Coupling Strength | $\beta$ | 1.007 | - |
| Modified Poynting Vector @ 128MV/m | $S_c$ | 4.5 | $W/\mu m^2$ |
| Pulse Heating @128MV/m | $\Delta T$ | 48.6 | K |
| $H_{Coupler}/H_{Cavity}$ | - | 1.15 | - |

**Fig. 8.** The IHEP Cool Copper C-band (C3) linac technology development.

As part of the SppC R&D program, the high field SC dipole magnet development has been conducted in IHEP with the baseline technology of the Iron-Based Superconducting (IBS) materials started in 2016. With the steady progress of the IBS material’s performance since 2016, it is foreseen that around 2035 the IBS SC cables would reach the design goal and be used to fabricate the high field SC dipole magnet of above 20 T. Aside from the SppC SC IBS high field magnet R&D, the in-kind contribution of the Canted-Cosine-Theta (CCT) SC correctors from China (headed by IHEP) to the HL-LHC project have all been delivered to CERN in 2026 satisfying the design requirements [3] as shown in Figure 9.

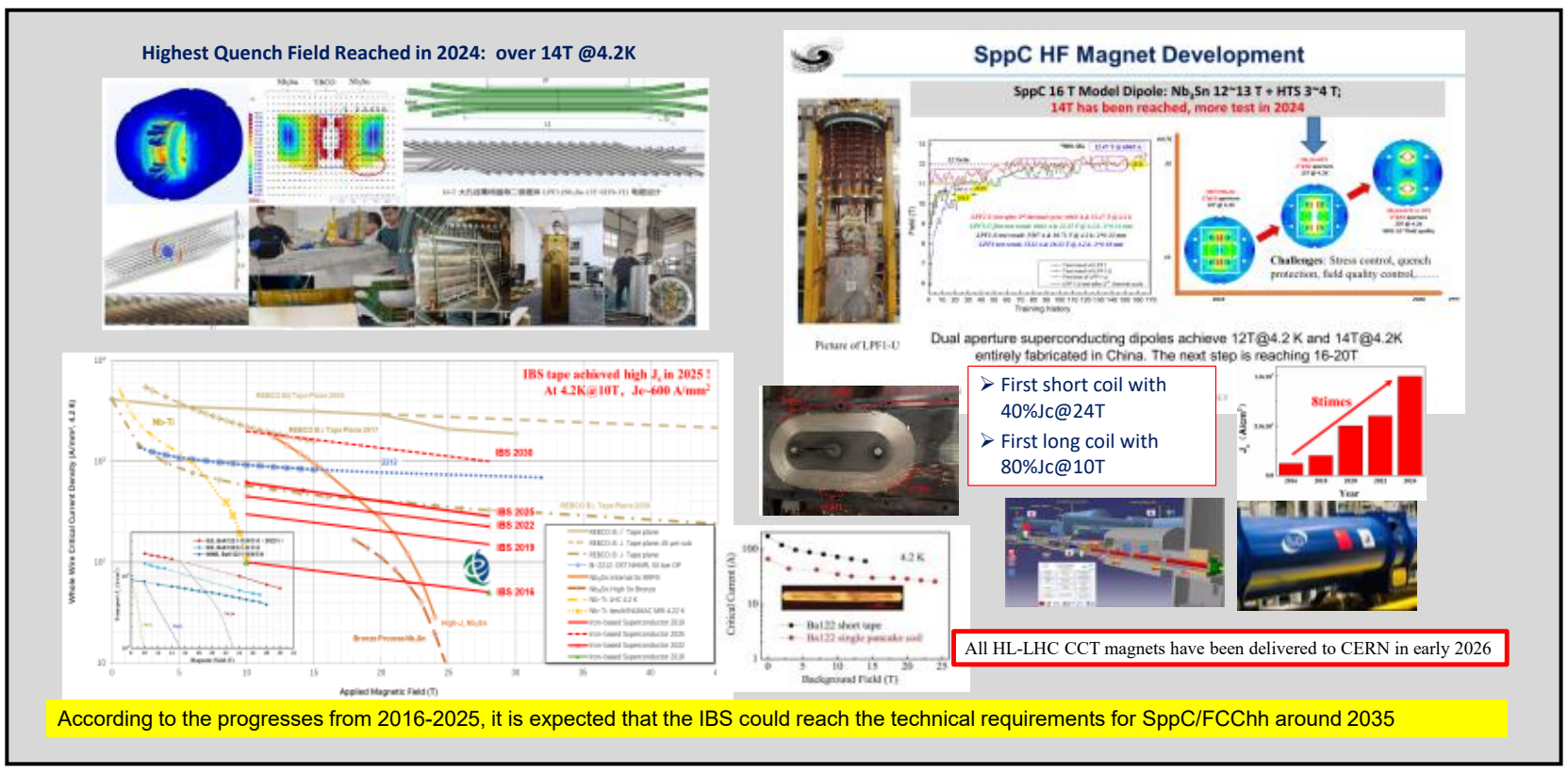

**Fig. 9.** The SppC high field SC dipole magnet development and the China in-kind contribution of CCT magnets to HL-LHC completed in 2026.

As far as the CEPC EDR site geological study is concerned, it has been started in the beginning of 2025 and completed in June 2026, concluding that the EDR site is possible for the construction of the CEPC with the tunnel depth of about 300 m underground, as shown in Figure 10.

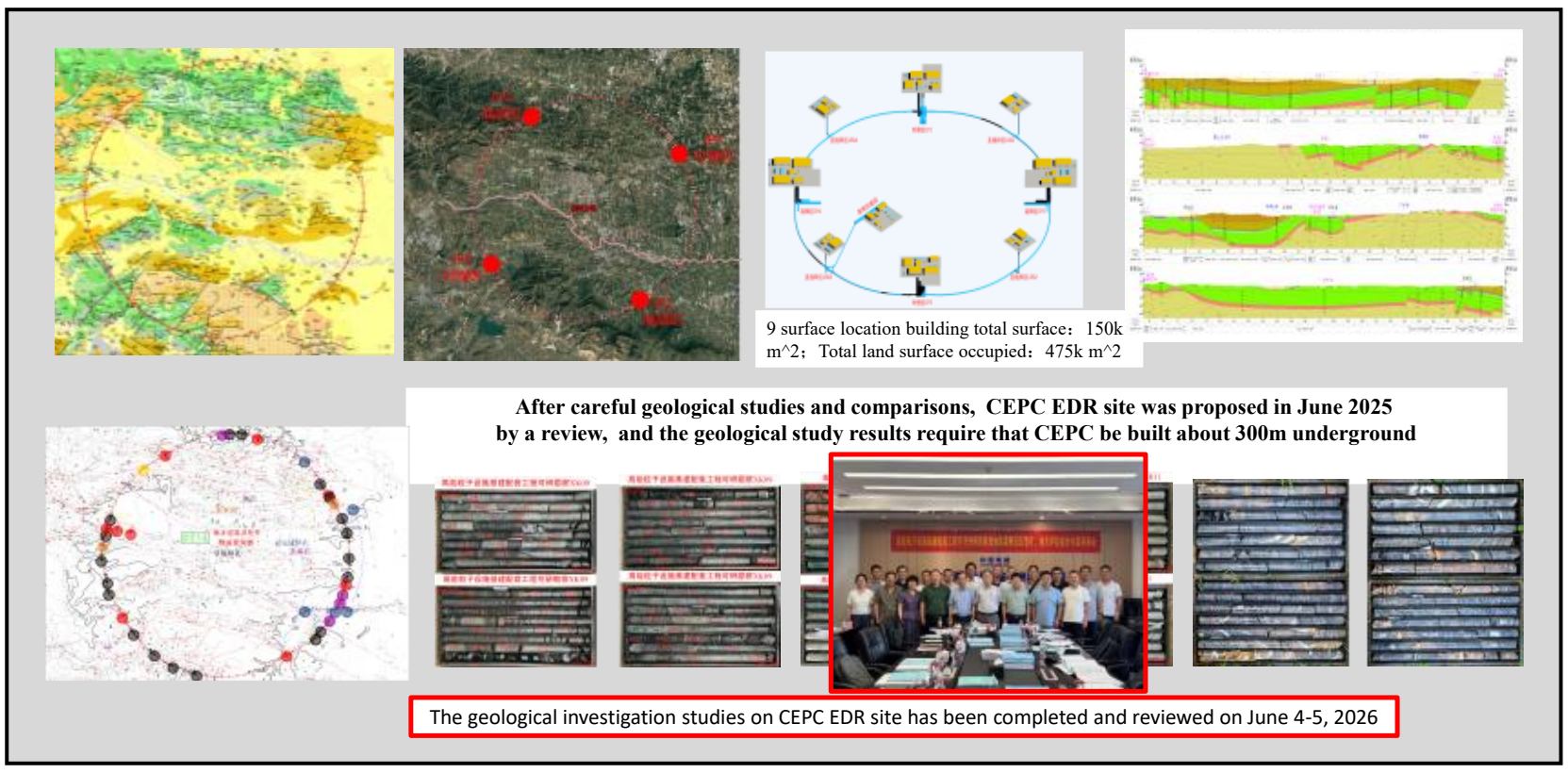

**Fig. 10.** The CEPC EDR site geological investigation completed in June 2026.

To facilitate the CEPC construction including the planning for the components’ fabrication, transportation, warehouse storage, installation, etc. a logistic software, named “VirStall”, has been developed as shown in Figure 11, to minimize the cost and guarantee the construction time.

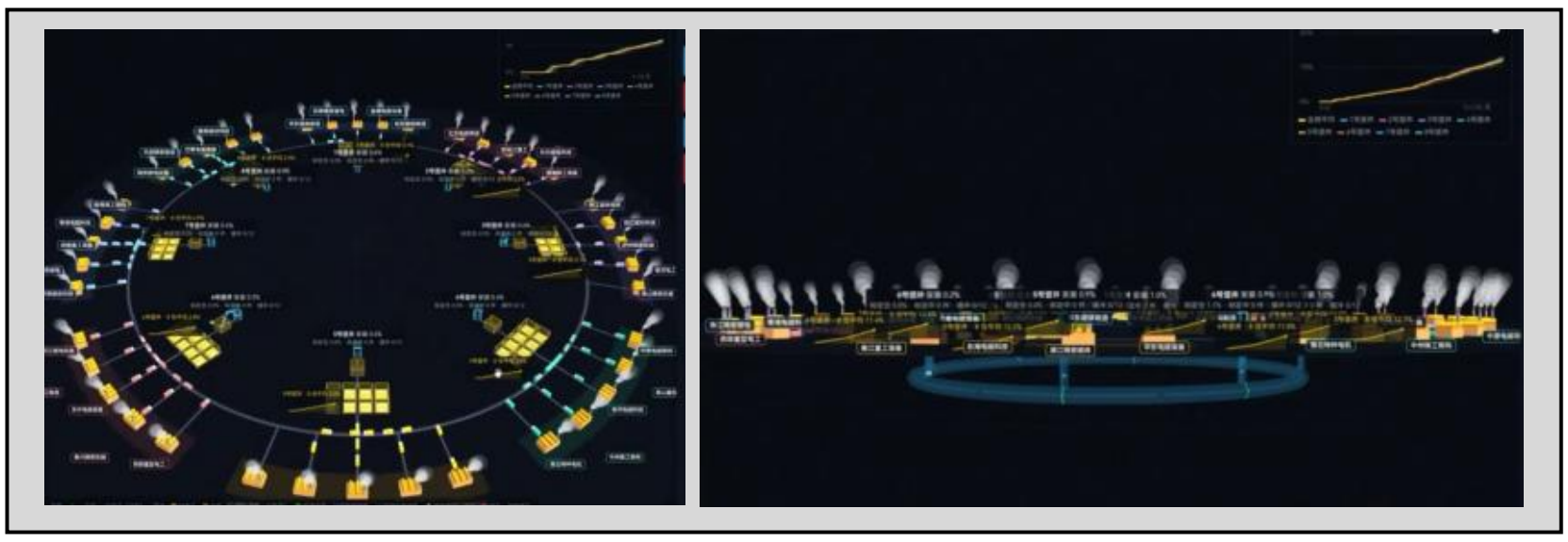

**Fig. 11.** The CEPC components’ mass production, warehouse storage, transportation, and installation logistic program, VirStall.

To guarantee the CEPC components’ industrial fabrications, the CEPC Industrial Promotion Consortium (CIPC) was established in Nov. 2017, which has played an important role in the CEPC TDR and EDR phases and will play a key role also during the construction phase together with the international partners’ collaborations and participations. For example, during TDR and EDR phases, a cryogenic refrigerator of 18 kW@4.5 K has been constructed, tested and used in the CIADS project. In terms of the capacity of the industrial production of 1.3 GHz 9-cell SC cavities, an annual yield of >500 cavities and ~100 cryomodule cold masses could be realized by the Chinese industries, in addition to high quality vacuum valves, high power klystrons and the conventional accelerator components, such as magnets and vacuum chambers, as shown in Figure 12.

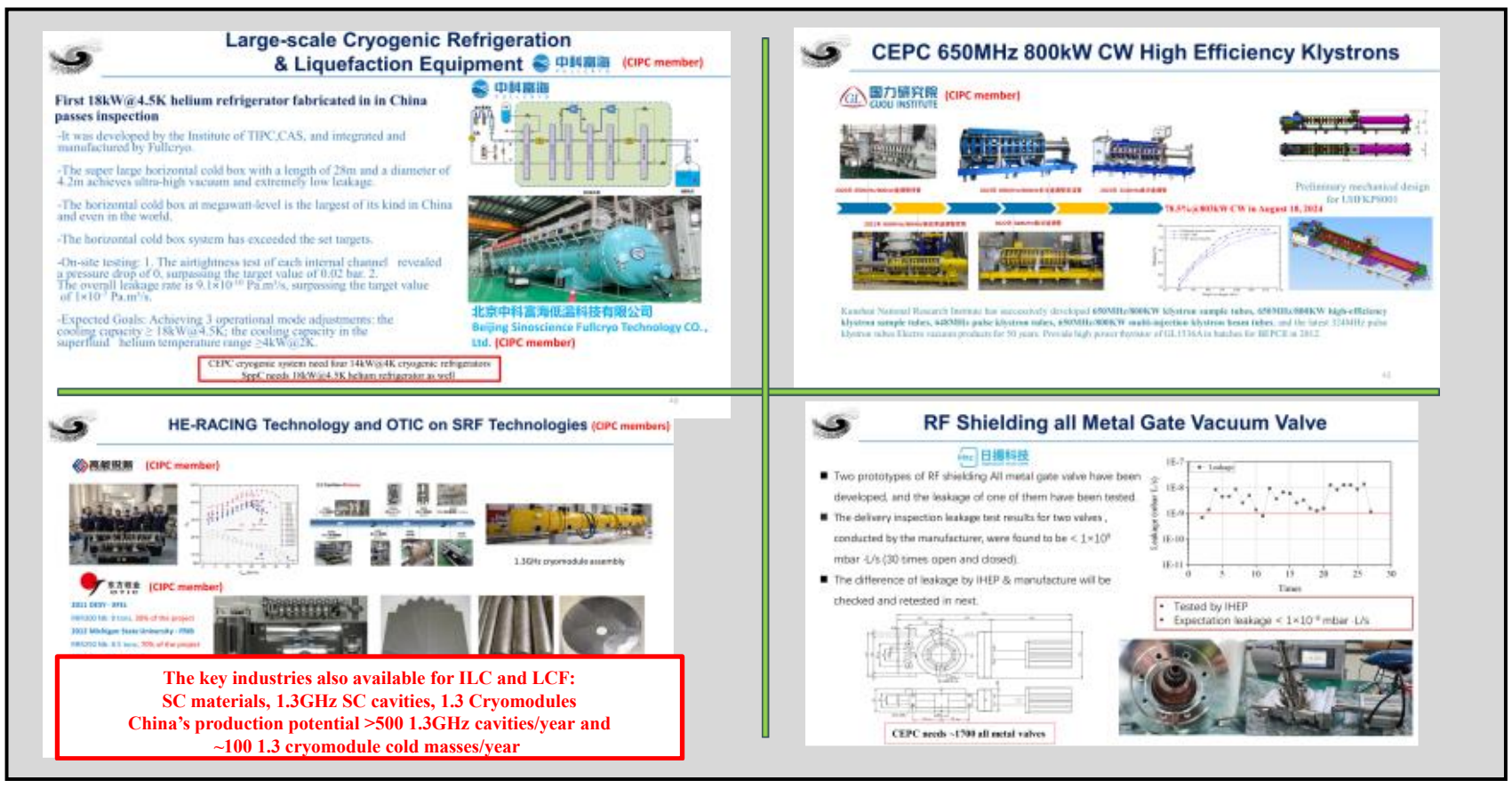

**Fig. 12.** The CEPC Industrial Promotion Consortium (CIPC) and its capabilities.

## 2.2 The BEPCII-U and BEPCII-UP projects

As the operating electron positron colliders in IHEP, BEPCII has been upgraded to BEPCII-U, by adding two new 500 MHz SC RF cryomodules and using new SC quadrupoles with the designed luminosity of $1.11×10^{33}cm^{-2}s^{-1}@2.35$ GeV, as shown in Figure 13[4]. As for the physics achievement of BESIII of BEPCII, the glueball has been confirmed in 2026 [5].

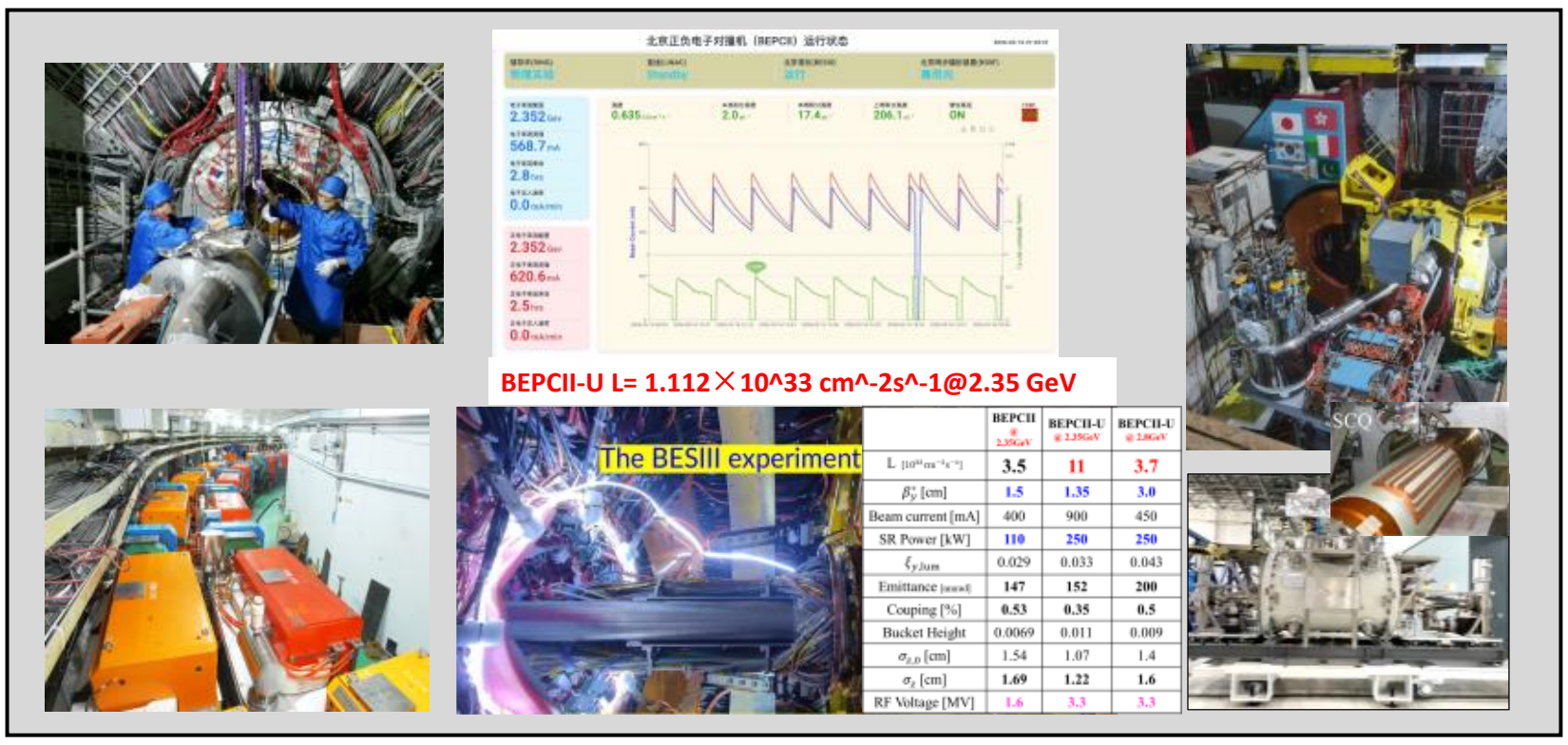

| | BEPCII @ 2.35GeV | BEPCII-U @ 2.35GeV | BEPCII-U @ 2.8GeV |
| --- | --- | --- | --- |
| L $[10^{32}cm^{-2}s^{-1}]$ | **3.5** | **11** | **3.7** |
| $\beta_y^*$ [cm] | **1.5** | **1.35** | **3.0** |
| Beam current [mA] | 400 | 900 | 450 |
| SR Power [kW] | **110** | **250** | **250** |
| $\xi_{y,lum}$ | 0.029 | 0.033 | 0.043 |
| Emittance [nmrad] | **147** | **152** | **200** |
| Couping [%] | **0.53** | **0.35** | **0.5** |
| Bucket Height | 0.0069 | 0.011 | 0.009 |
| $\sigma_{z,0}$ [cm] | 1.54 | 1.07 | 1.4 |
| $\sigma_z$ [cm] | **1.69** | **1.22** | **1.6** |
| RF Voltage [MV] | 1.6 | 3.3 | 3.3 |

**Fig. 13.** The BEPCII-U was completed in 2025 and reached the design luminosity goal in 2026.

To further explore the physics capacity of the BEPCII, a new project called the BEPCII-UP has started its feasibility studies with the aim of increasing the luminosity up to $1×10^{34}cm^{-2}s^{-1}@1.89$ GeV, and could operate at lower energy around 1 GeV for R values’ measurement, for example. The key accelerator upgrade issues of the BEPCII-UP are the adding of a 200 MeV positron damping ring, two SC wigglers, and the crab-waist scheme with new SC quadrupoles as shown in Figure 14. The importance of the BEPCII-UP project is that in addition to improving the physics potential of BEPCII-UP, it could be a test platform also for the future electron positron colliders employing the crab-waist scheme, such as CEPC and FCCee, etc.

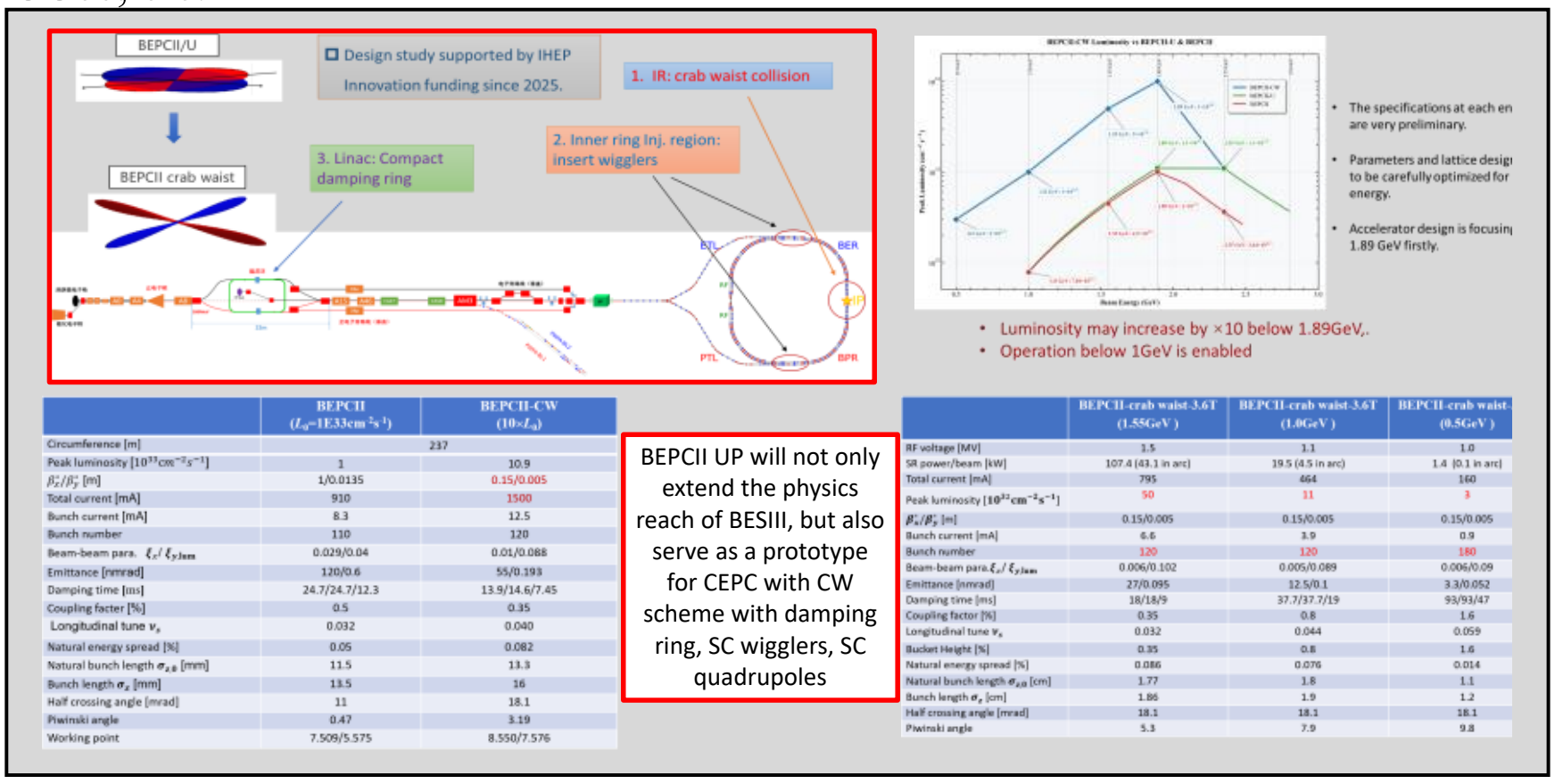

| | BEPCII ($L_0$=1E33$cm^{-2}s^{-1}$) | BEPCII-CW ($10 \times L_0$) |
| --- | --- | --- |
| Circumference [m] | 237 | |
| Peak luminosity [$10^{33}cm^{-2}s^{-1}$] | 1 | 10.9 |
| $\beta_x^*/\beta_y^*$ [m] | 1/0.0135 | 0.15/0.005 |
| Total current [mA] | 910 | 1500 |
| Bunch current [mA] | 8.3 | 12.5 |
| Bunch number | 110 | 120 |
| Beam-beam para. $\xi_x/\xi_{y,lum}$ | 0.029/0.04 | 0.01/0.088 |
| Emittance [nmrad] | 120/0.6 | 55/0.193 |
| Damping time [ms] | 24.7/24.7/12.3 | 13.9/14.6/7.45 |
| Coupling facter [%] | 0.5 | 0.35 |
| Longitudinal tune $\nu_s$ | 0.032 | 0.040 |
| Natural energy spread [%] | 0.05 | 0.082 |
| Natural bunch length $\sigma_{z,0}$ [mm] | 11.5 | 13.3 |
| Bunch length $\sigma_z$ [mm] | 13.5 | 16 |
| Half crossing angle [mrad] | 11 | 18.1 |
| Piwinski angle | 0.47 | 3.19 |
| Working point | 7.509/5.575 | 8.550/7.576 |

| | BEPCII-crab waist-3.6T (1.55GeV ) | BEPCII-crab waist-3.6T (1.0GeV ) | BEPCII-crab waist- (0.5GeV ) |
| --- | --- | --- | --- |
| RF voltage [MV] | 1.5 | 1.1 | 1.0 |
| SR power/beam [kW] | 107.4 (43.1 in arc) | 19.5 (4.5 in arc) | 1.4 (0.1 in arc) |
| Total current [mA] | 795 | 464 | 160 |
| Peak luminosity [$10^{32}cm^{-2}s^{-1}$] | 50 | 11 | 3 |
| $\beta_x^*/\beta_y^*$ [m] | 0.15/0.005 | 0.15/0.005 | 0.15/0.005 |
| Bunch current [mA] | 6.6 | 3.9 | 0.9 |
| Bunch number | 120 | 120 | 180 |
| Beam-beam para.$\xi_x/\xi_{y,lum}$ | 0.006/0.102 | 0.005/0.089 | 0.006/0.09 |
| Emittance [nmrad] | 27/0.095 | 12.5/0.1 | 3.3/0.052 |
| Damping time [ms] | 18/18/9 | 37.7/37.7/19 | 93/93/47 |
| Coupling factor [%] | 0.35 | 0.8 | 1.6 |
| Longitudinal tune $\nu_s$ | 0.032 | 0.044 | 0.059 |
| Bucket Height [%] | 0.35 | 0.8 | 1.6 |
| Natural energy spread [%] | 0.086 | 0.076 | 0.014 |
| Natural bunch length $\sigma_{z,0}$ [cm] | 1.77 | 1.8 | 1.1 |
| Bunch length $\sigma_z$ [cm] | 1.86 | 1.9 | 1.2 |
| Half crossing angle [mrad] | 18.1 | 18.1 | 18.1 |
| Piwinski angle | 5.3 | 7.9 | 9.8 |

**Fig. 14.** The BEPCII-UP layout and parameter tables.

## 2.3 Plasma acceleration test facility based on BEPCII injection linac

To study the beam driven and laser driven plasma accelerator technologies for the CEPC injector, FEL and future plasma accelerator based electron positron linear colliders, a plasma accelerator test facility has been established in IHEP based on the BEPCII 2 GeV electron and positron linac injector, together with a newly developed electron beam line based on an L-band photocathode RF gun. The main scientific goals among others, are the positron beam acceleration and staging, which are the key technologies for the CEPC plasma injector as an alternative option and the future plasma accelerator based linear colliders. This facility started construction in 2024 and its beams have been obtained at the two interaction points in April 2026, and the plasma acceleration experiments will be conducted at the end of 2026, as shown in Figure 15[6].

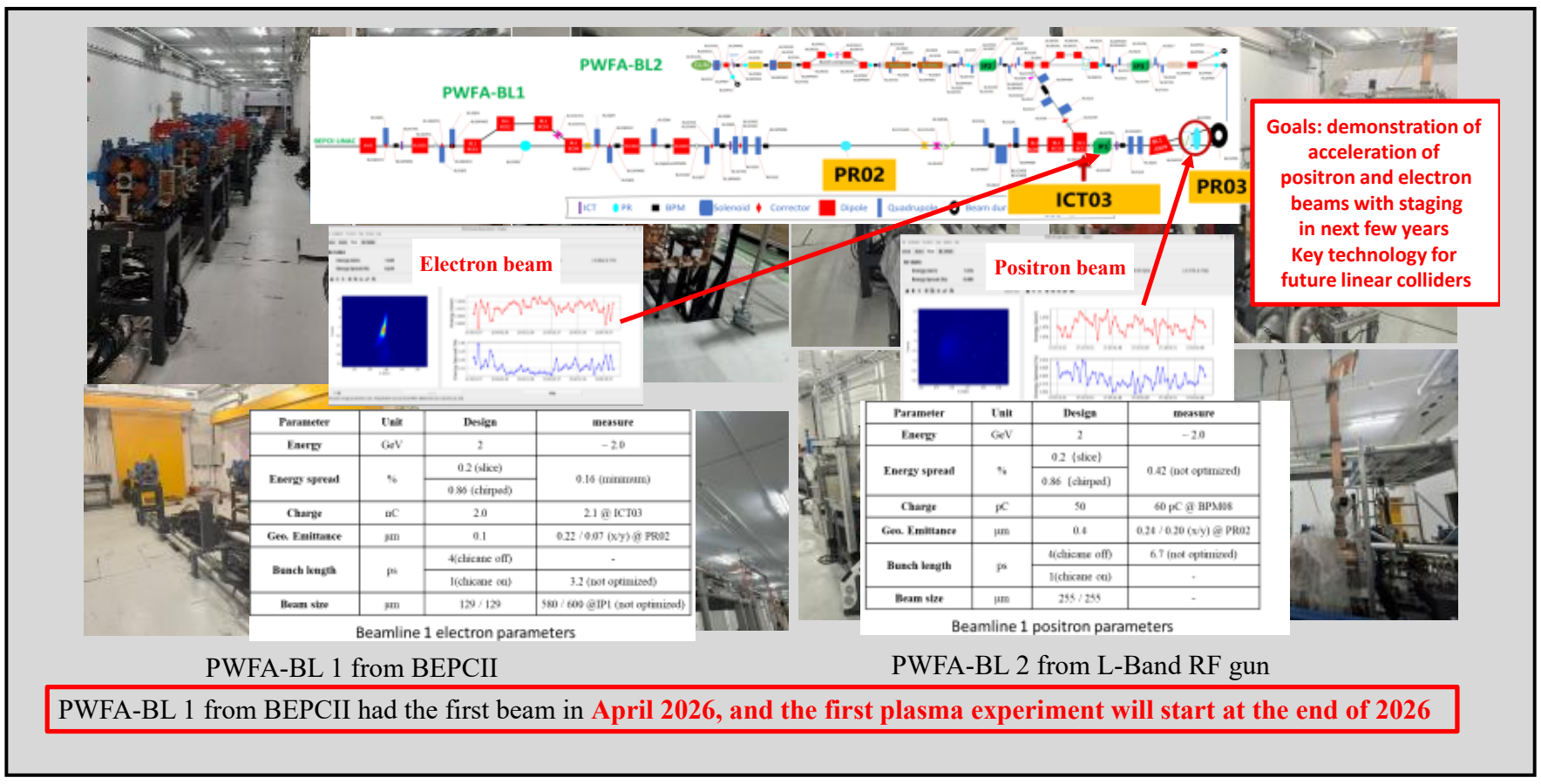

| Parameter | Unit | Design | measure |
| --- | --- | --- | --- |
| **Energy** | GeV | 2 | ~ 2.0 |
| **Energy spread** | % | 0.2 (slice) | 0.16 (minimum) |
| | | 0.86 (chirped) | |
| **Charge** | nC | 2.0 | 2.1 @ ICT03 |
| **Geo. Emittance** | μm | 0.1 | 0.22 / 0.07 (x/y) @ PR02 |
| **Bunch length** | ps | 4(chicane off) | - |
| | | 1(chicane on) | 3.2 (not optimized) |
| **Beam size** | μm | 129 / 129 | 580 / 600 @IP1 (not optimized) |

Beamline 1 electron parameters

| Parameter | Unit | Design | measure |
| --- | --- | --- | --- |
| **Energy** | GeV | 2 | ~ 2.0 |
| **Energy spread** | % | 0.2 (slice) | 0.42 (not optimized) |
| | | 0.86 (chirped) | |
| **Charge** | pC | 50 | 60 pC @ BPM08 |
| **Geo. Emittance** | μm | 0.4 | 0.24 / 0.20 (x/y) @ PR02 |
| **Bunch length** | ps | 4(chicane off) | 6.7 (not optimized) |
| | | 1(chicane on) | - |
| **Beam size** | μm | 255 / 255 | - |

Beamline 1 positron parameters

**Fig. 15.** The IHEP plasma accelerator test facility based on BEPCII linac injector and a new beam line based on an L-band photocathode RF gun.

# 3 CEPC Detector reference Design Report and AGORA

After the completion of the CEPC accelerator TDR in 2023, the CEPC detector reference design report was completed in 2025[7] and later named as AGORA, proposed both for CEPC and FCCee, as shown in Figure 16, where the structure and the performance parameters are indicated. A close collaboration between the AGORA and FCCee detector groups is ongoing, including the relevant MDI issues. In addition to the AGORA, the detector technologies’ R&D activities in China have strong international collaborations within DRD framework as well.

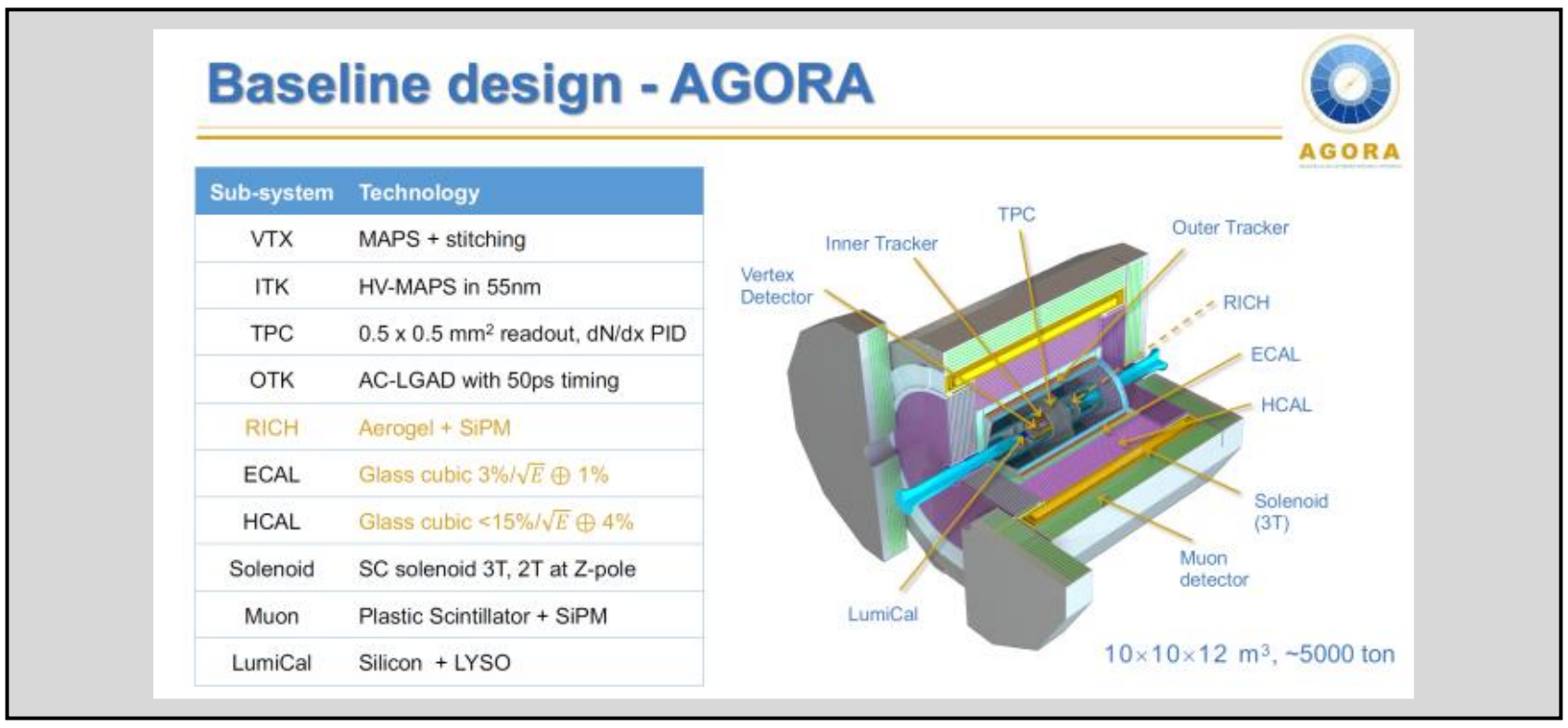

| Sub-system | Technology |
| --- | --- |
| VTX | MAPS + stitching |
| ITK | HV-MAPS in 55nm |
| TPC | 0.5 x 0.5 $mm^2$ readout, dN/dx PID |
| OTK | AC-LGAD with 50ps timing |
| RICH | Aerogel + SiPM |
| ECAL | Glass cubic $3\%/\sqrt{E} \oplus 1\%$ |
| HCAL | Glass cubic $<15\%/\sqrt{E} \oplus 4\%$ |
| Solenoid | SC solenoid 3T, 2T at Z-pole |
| Muon | Plastic Scintillator + SiPM |
| LumiCal | Silicon + LYSO |

**Fig. 16.** The layout and parameters of the CEPC detector, AGORA.

# 4 Perspective and Conclusions

As the CEPC host laboratory, IHEP, after more than 50 years development, its research scope and the facilities are shown in Figure 17, with its key task being the high energy physics, as it is named in 1973 to distinguish itself from other nuclear physics research dedicated institutions in China.

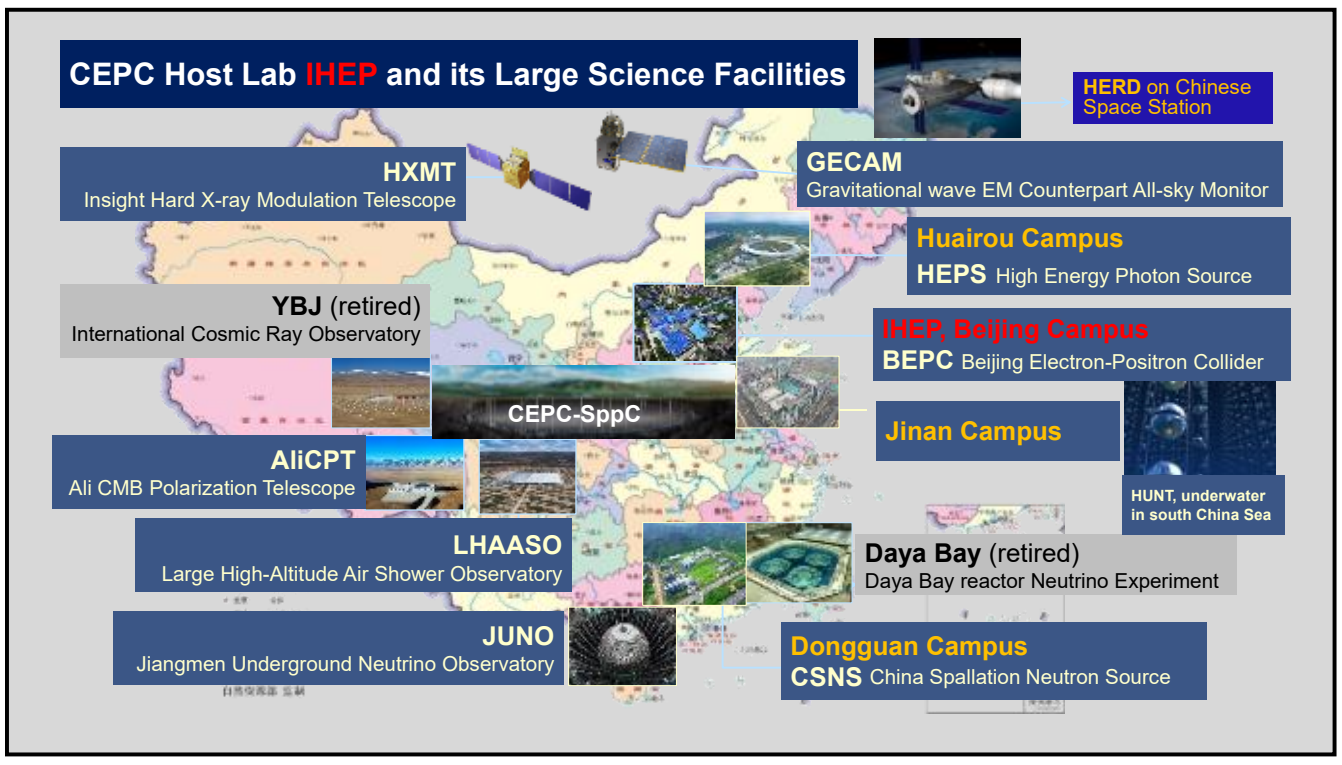

**Fig. 17.** The research scope and the scientific facilities of IHEP, the host laboratory of the CEPC (Courtesy of IHEP).

Concerning the accelerator based large science facilities funded in China within the last 10 years, the total investment went up to 39.05 B RMB, higher than the CEPC EDR cost of 38 B RMB, as shown in Table 2. As the CEPC host country, China's key economic parameters' evolution history and the potential perspectives compared with those of the world are shown in Figure 18. All the above analyzed aspects form solid bases for the CEPC's construction, operation, and the international collaborations with strong industry participation and contributions, such as the CEPC Industrial Promotion Consortium (CIPC), established in Nov. 2017.

**Table 2.** The accelerator based large facilities’ completion in China between 2025-2031 of total 39.05 B RMB.

| Project | Machine type | Location | Cost (B RMB) | Completion |
| --- | --- | --- | --- | --- |
| BEPCII-U | e+e- collider 2.8 GeV/beam | IHEP(Beijing) | 0.15 | 2025 |
| HEPS | 4th generation light source of 6 GeV | IHEP (Huairou) | 5 | 2025 |
| HALF | 4th generation light source of 2.2 GeV | USTC (Hefei) | 2.8 | 2028 |
| SHINE | Hard XFEL of 8GeV | STU, SARI (Shanghai) | 10 | 2027 |
| S3XFEL | S3XFEL of 2.5 GeV | Shenzhen IASF | 11.4 | 2031 |
| HIAF | Heavy Ion Accelerator Facility | IMP, Huizhou | 2.8 | 2025 |
| CIADS | Nuclear waste transmutation | IMP, Huizhou | 4 | 2027 |
| CSNS-II | Spallation Neutron Source upgrade | IHEP, Dongguan | 2.9 | 2029 |

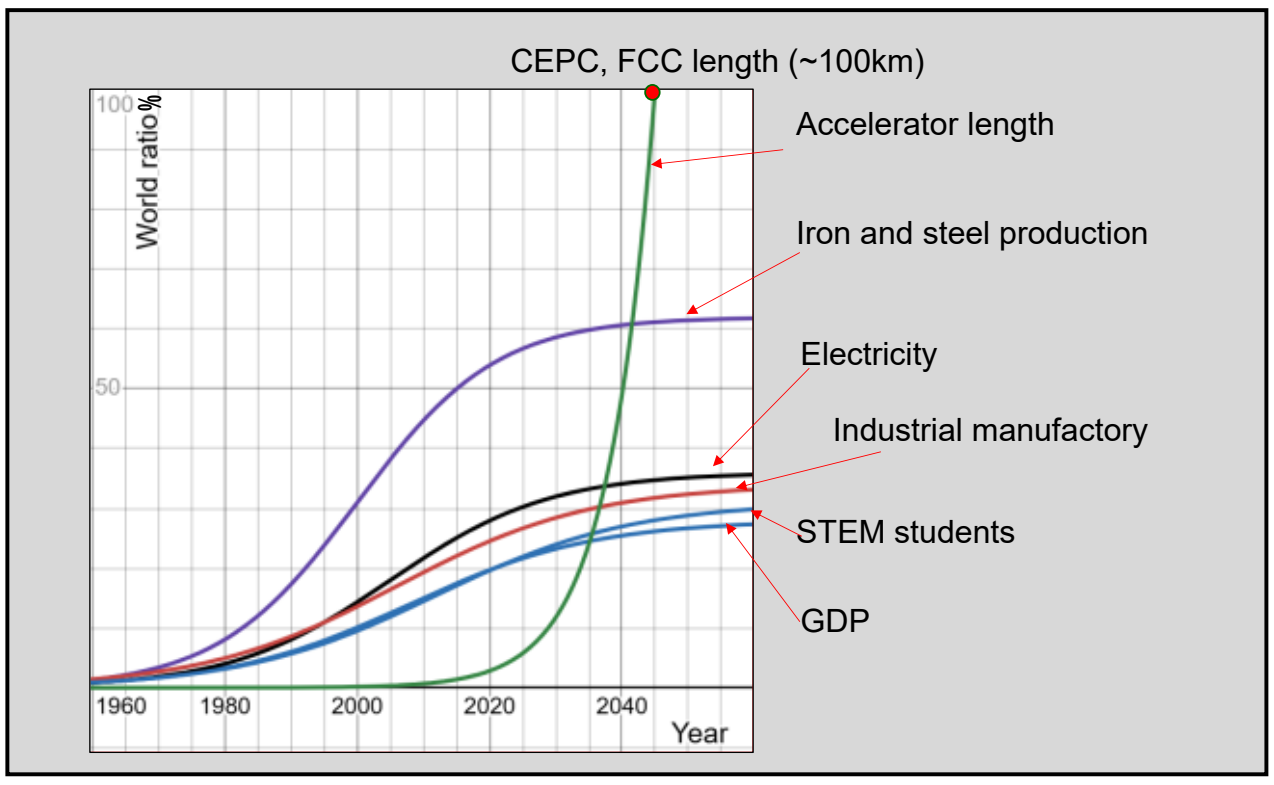

**Fig. 18.** China’s key economic parameters’ evolution history and the potential perspectives compared with those of the world.

Since the discovery of the Higgs boson on LHC at CERN on July 4, 2012, the high energy community’s efforts towards an early Higgs factory and beyond have been increased steadily both for circular and linear colliders, such as CEPC-SppC, FCC, ILC and CLIC, etc., and the CEPC-SppC is working with the high energy physics community to realize this inevitable scientific goal somewhere and someday in the world[8].

# 5 Acknowledgements

Thanks go to the CEPC-SppC teams’ hard works, international and CIPC collaborations. Special thanks go to CEPC IB (all the Universities and Institutes) , SC, IAC, IARC and IDRC committee’s advices, suggestions and supports.